\documentclass[conference,letterpaper]{IEEEtran}

\pdftrailerid{}

\usepackage[T1]{fontenc}
\usepackage[utf8]{inputenc}
\usepackage{amsmath,amssymb,amsfonts,amsthm,mathtools}
\usepackage{booktabs}
\usepackage{cite}
\usepackage{url}
\usepackage{tikz}
\usetikzlibrary{positioning,arrows.meta}
\usepackage[acronym]{glossaries}
\newacronym[longplural={Markov decision processes}]{mdp}{MDP}{Markov decision process}
\newacronym{kl}{KL}{Kullback-Leibler}
\newacronym{crd}{CRD}{cumulative reward difference}

\usetikzlibrary{positioning,arrows.meta,shadows}
\usepackage{fontawesome5}

\newif\ifstudentaward \studentawardfalse 

\newtheorem{theorem}{Theorem}
\newtheorem{lemma}{Lemma}

\theoremstyle{definition}
\newtheorem{assumption}{Assumption}
\theoremstyle{remark}
\newtheorem{remark}{Remark}

\DeclareMathOperator{\spn}{sp}
\DeclareMathOperator*{\argmax}{arg\,max}
\newcommand{\KL}[2]{D_{\mathrm{KL}}(#1\,\|\,#2)}
\newcommand{\TV}[2]{D_{\mathrm{TV}}(#1,#2)}
\newcommand{\E}{\mathbb{E}}
\newcommand{\cS}{\mathcal{S}}
\newcommand{\cA}{\mathcal{A}}
\newcommand{\Jbar}{\bar{J}}
\newcommand{\inp}[2]{\langle #1,#2\rangle}
\newcommand{\eps}{\varepsilon}

\begin{document}

\title{A Square-Root Law for Covert Control of\\ Markov Decision Processes}

\author{\IEEEauthorblockN{Edoardo David Santi, Gongpu Chen, and Deniz G\"und\"uz}
\IEEEauthorblockA{Department of Electrical and Electronic Engineering, Imperial College London, London, UK\\
Email: \{eds17, gongpu.chen, d.gunduz\}@ic.ac.uk}}

\maketitle

\begin{abstract}
We consider the following scenario: an adversary takes over the actuator of a Markov decision process and replaces the default policy with its own, while a supervisor observes the state trajectory for signs of tampering. We ask how much expected reward the adversary can gain over $n$ steps when the \gls{kl} divergence between the attacked and the default trajectory laws is limited by a budget, which lower-bounds the sum of the false-alarm and missed-detection probabilities of any detector. We first prove a \emph{gain--information inequality}: for every adversarial policy, including randomized and history-dependent ones, the gain is at most a constant times the square root of the product of the horizon and the \gls{kl} divergence. A fixed \gls{kl} budget therefore caps the gain at order $\sqrt{n}$. Conversely, if the default policy is not gain optimal for the adversary, a stationary policy that deviates from it by order $1/\sqrt{n}$ stays within the \gls{kl} budget and attains this order. Finally, we replace the \gls{kl} budget by a direct constraint on the detection error. The square-root law then persists for stationary attacks, but we show that an adversary with one bit of memory can gain linearly in $n$.%
\ifstudentaward{} THIS PAPER IS ELIGIBLE FOR THE STUDENT PAPER AWARD.\fi
\end{abstract}

\section{Introduction}

Consider a controlled stochastic system whose actuator has been compromised, where the adversary  can replace the prescribed policy to increase its own reward. A supervisor observes the resulting state sequence but cannot see which actions the actuator executes. Over $n$ steps, how much additional reward can the adversary gain while keeping the observed state trajectory difficult to distinguish from one generated by the prescribed policy? This paper quantifies that trade-off for finite \glspl{mdp}.

The square-root law of covert communication is a well-known analogous result: the number of information bits that can be sent over $n$ channel uses if a warden must remain unable to tell whether communication takes place scales as $\sqrt{n}$ \cite{bash2013limits,bloch2016covert,wang2016fundamental}. The underlying mechanism is that the benefit of a small perturbation is linear in its size while its detectability is quadratic. In an \gls{mdp}, however, an action also changes the distribution of the next state, and hence, of all subsequent states, the rewards collected there, and the statistical evidence that the supervisor accumulates. This paper explores whether the square-root law survives this temporal coupling, and against which class of adversaries.

\emph{Contributions.} We measure the covertness of an attack by the \gls{kl} divergence $K_n$ between the laws of the state trajectory under the adversarial and the default policies, and its impact by the \gls{crd}, the difference in expected cumulative reward between the two policies over $n$ steps. In particular, we obtain the following results:
\begin{itemize}
\item \emph{Gain--information inequality} (Theorem~\ref{thm:master}). For every adversarial policy, the \gls{crd} is at most $(C_\pi\sqrt{n}+\mathcal{O}(1))\sqrt{K_n}$ with an explicit constant $C_\pi$. The policy may be randomized, time varying, and dependent on the entire history.
\item \emph{Converse} (Theorem~\ref{thm:converse}). If $K_n\le 2\eps^2$, the \gls{crd} is at most $\eps(\sqrt{2}\,C_\pi\sqrt{n}+\mathcal{O}(1))$, for every $n$.
\item \emph{Achievability} (Theorem~\ref{thm:achiev}). A stationary mixture of the default policy and a greedy policy, with weight of order $\eps/\sqrt{n}$ on the latter, satisfies the budget and has \gls{crd} of order $\eps\sqrt{n}$ whenever some action has positive long-run advantage for the adversary.
\item \emph{Square-root law} (Theorem~\ref{cor:law}). The largest \gls{crd} within the budget is of order $\sqrt n$ if the default policy is not gain optimal for the adversary, and bounded in $n$ otherwise. No intermediate growth rate is possible.
\item \emph{Total variation} (Theorem~\ref{thm:tv}). If only the detection error is constrained, stationary attacks still obey a square-root law, whereas an attack that randomizes once and remembers the outcome can have a linear \gls{crd}.
\end{itemize}
Our proofs rely on the advantage function of the default policy, the long-run excess reward of taking a given action once and then following the default policy. It contains the whole effect of an action on future rewards, so the gain becomes a sum of per-step terms, each of which can be compared with the information revealed at that step.

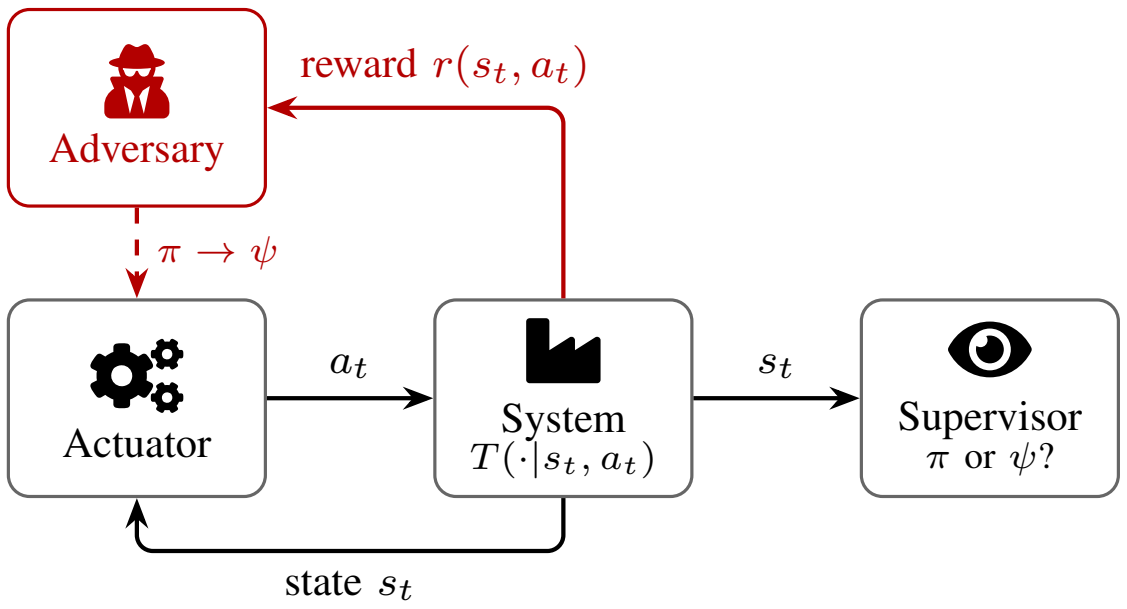
\begin{figure}[!t]
\centering
\begin{tikzpicture}[
  font=\footnotesize, >={Stealth[length=2mm]},
  ent/.style={draw=black!60, rounded corners=4pt, minimum width=17mm, minimum height=13mm,
              align=center, inner sep=2pt, line width=0.6pt},
  ico/.style={font=\Large},
  flow/.style={->, line width=0.8pt, rounded corners=3pt}]
\node[ent] (act) {{\Large\faCogs}\\[1pt]Actuator};
\node[ent, right=11mm of act] (mdp) {{\Large\faIndustry}\\[1pt]System\\[-2pt]{\scriptsize $T(\cdot|s_t,a_t)$}};
\node[ent, right=11mm of mdp] (sup) {{\Large\faEye}\\[1pt]Supervisor\\[-2pt]{\scriptsize $\pi$ or $\psi$?}};
\node[ent, draw=red!70!black, text=red!70!black, above=6mm of act] (adv) {{\Large\faUserSecret}\\[1pt]Adversary};
\draw[flow] (act) -- node[above]{$a_t$} (mdp);
\draw[flow] (mdp) -- node[above]{$s_t$} (sup);
\draw[flow] (mdp.south) -- ++(0,-3.5mm) -| node[pos=0.25,below]{state $s_t$} (act.south);
\draw[flow, dashed, red!70!black] (adv) -- node[right, font=\scriptsize]{$\pi\to\psi$} (act);
\draw[flow, red!70!black] (mdp.north) |- node[pos=0.75,above,xshift=2mm]{reward $r(s_t,a_t)$} (adv.east);
\end{tikzpicture}
\caption{The adversary may replace the default policy $\pi$ by $\psi$. The supervisor knows $\pi$, sees the states, and decides which policy was run.}
\label{fig:system}
\end{figure}

\emph{Related work.} Covert control was introduced for linear systems in \cite{amihood2022covertly,amihood2024covertly}, and stealthy attacks on linear systems under \gls{kl}-type constraints are studied in \cite{bai2017data,bai2017kalman}. For \glspl{mdp} and reinforcement learning, several works compute or learn attacks or deceptive policies whose statistical detectability is limited \cite{karabag2022deception,karabag2023deception,russo2022balancing,franzmeyer2024illusory,puthumanaillam2025online,ma2024covert}. They address the computation of such policies rather than how the attainable reward scales with the horizon. Our earlier work \cite{santi2025covert} studied the infinite-horizon regime, in which a stationary attack is either perfectly covert or eventually detected with certainty, and derived the corresponding error exponents. Square-root laws are known for covert sensing, best-arm identification and bandits \cite{blochcovertsensing,chang2022covert,vurankaya2025deceptive}, but these settings have no state, so the temporal coupling treated here does not arise. 

\section{Problem Formulation}\label{sec:model}

\subsection{Model}
An \gls{mdp} has finite state and action sets $\cS$ and $\cA$, a kernel $T(s'|s,a)$, and an initial distribution $d_0$. A supervisor expects the system to run under a stationary \emph{default policy} $\pi(a|s)$, which induces the kernel $T^\pi(s'|s)=\sum_a\pi(a|s)T(s'|s,a)$. As shown in Fig.~\ref{fig:system}, an adversary in control of the actuator follows instead a policy $\psi=(\psi_0,\psi_1,\dots)$, where $\psi_t$ maps the history $(s_0,a_0,\dots,a_{t-1},s_t)$ to a distribution on $\cA$. Let $\Pi$ be the set of all such policies. The supervisor observes the states $s^n:=(s_0,\dots,s_n)$, but neither the actions nor the rewards.

The adversary aims to maximize its expected private reward over the $n$ steps, $J_n(\psi):=\E_\psi[\sum_{t=0}^{n-1}r(s_t,a_t)]$, where $\E_\psi$ denotes expectation when $s_0\sim d_0$ and actions are drawn from $\psi$, while altering the statistics of $s^n$ little enough that the supervisor cannot reliably tell $\psi$ from $\pi$. Since $J_n(\pi)$ does not depend on $\psi$, this is equivalent to maximizing the \gls{crd}
\begin{equation*}
\Delta J_n(\psi):=J_n(\psi)-J_n(\pi)
\end{equation*}
subject to a covertness constraint, which we specify next.

\subsection{Covertness}
Let $P_n^\psi$ be the law of $s^n$ under $\psi$, and let $\alpha_n$ and $\beta_n$ be the false-alarm and missed-detection probabilities of a test between $P_n^\pi$ and $P_n^\psi$. We call $\psi$ \emph{$\eps$-covert} if $\alpha_n+\beta_n\ge1-\eps$ for every test. Since the smallest value of $\alpha_n+\beta_n$ is $1-\TV{P_n^\psi}{P_n^\pi}$ \cite{lehmann2005testing}, where $\TV{P}{Q}=\tfrac12\|P-Q\|_1$, this holds if and only if $\TV{P_n^\psi}{P_n^\pi}\le\eps$. By Pinsker's inequality, the \gls{kl} budget
\begin{equation}\label{eq:budget}
K_n(\psi):=\KL{P_n^\psi}{P_n^\pi}\le2\eps^2,\qquad \eps\in[0,1],
\end{equation}
with the divergence measured in nats, is a sufficient but not necessary condition for $\varepsilon$-covertness. We say that $\psi$ \emph{meets the budget} if \eqref{eq:budget} holds. 

\subsection{Assumptions}
Let $T_s$ be the $|\cS|\times|\cA|$ matrix with entries $[T_s]_{s',a}=T(s'|s,a)$, so that $T^\pi(\cdot|s)=T_s\pi(\cdot|s)$. We also write $T^\pi$ for the $|\cS|\times|\cS|$ matrix with entries $[T^\pi]_{s,s'}=T^\pi(s'|s)$. We say that action $a$ is \emph{admissible} in state $s$ if $T(s'|s,a)=0$ whenever $T^\pi(s'|s)=0$, and let $\cA(s)$ be the set of such actions, which contains the support of $\pi(\cdot|s)$. A policy that takes an inadmissible action with positive probability makes a state trajectory that is impossible under $\pi$ possible, so $K_n(\psi)=\infty$. Accordingly, we make the following two assumptions throughout the paper:

\begin{assumption}\label{ass:irr}
The Markov chain with kernel $T^\pi$ is irreducible.
\end{assumption}

The default chain is assumed to be irreducible but allowed to be periodic, and no restrictions are needed on the chains induced by the adversary. 

\begin{assumption}\label{ass:id}
For each $s\mathrel \in \cS$, the columns of $T_s$ corresponding to admissible actions are linearly independent.
\end{assumption}

Assumption~\ref{ass:id} ensures that, in each state $s$, the action distribution over $\cA(s)$ is uniquely determined by the induced next-state distribution. To quantify this, let $x$ be the difference between two such distributions, so that $\mathbf{1}^\top x=0$, where $\mathbf{1}$ is the all-ones vector, and define the \emph{identifiability constant}
\begin{equation}\label{eq:cs}
c_s:=\min\Big\{\frac{\|T_sx\|_1}{\|x\|_1}:x\ne0,\ \mathbf{1}^\top x=0\Big\}\in[0,1],
\end{equation}
where $x$ is supported on $\cA(s)$, and $c_s:=1$ if $|\cA(s)|=1$. The constant $c_s$ measures the sensitivity of the next-state distribution to changes in the action distribution in state $s$. Assumption~\ref{ass:id} is equivalent to $c_s>0$ for all $s$. Indeed, since $T_s$ is column-stochastic, $T_sx=0$ implies $\mathbf{1}^\top x=\mathbf{1}^\top T_sx=0$. Hence, it suffices to check linear independence over zero-sum vectors. 
If $c_s=0$ for some $s$, there may exist an action distribution $\mu$ such that $T_s\mu=T_s\pi(\cdot|s)$ and $\langle\mu-\pi(\cdot|s),r(s,\cdot)\rangle>0$. By replacing $\pi(\cdot|s)$ with $\mu$, the adversary can then increase its expected reward at each visit to $s$ while leaving the law of the entire state trajectory unchanged. Such perfectly covert attacks are characterized in \cite{santi2025covert}.

\subsection{Bias and Advantage}
Let $d^\pi$ be the stationary distribution of $T^\pi$, i.e., $(d^\pi)^\top T^\pi = (d^\pi)^\top$, with $\mathbf{1}^\top d^\pi = 1$, and let $r^\pi(s):=\sum_a\pi(a|s)r(s,a)$ and $\Jbar:=\inp{d^\pi}{r^\pi}$. Under Assumption~\ref{ass:irr}, for any vector $f\in\mathbb{R}^{|\cS|}$, the Poisson equation
\begin{equation}\label{eq:poisson}
u-T^\pi u=f-\inp{d^\pi}{f}\mathbf{1}
\end{equation}
has a solution $u\in\mathbb{R}^{|\cS|}$, unique up to an additive multiple of $\mathbf{1}$ \cite{puterman}. Let $h$ be any solution of \eqref{eq:poisson} for $f=r^\pi$, referred to as the \emph{bias vector}. Since $h\in\mathbb{R}^{|\cS|}$ is unique up to an additive constant, its span $\spn(h):=\max_sh(s)-\min_sh(s)$ is well defined and finite. The \emph{advantage function}, which is also invariant to the choice of this constant, is defined as
\begin{equation}\label{eq:adv}
A(s,a):=r(s,a)-\Jbar+\sum_{s'}T(s'|s,a)h(s')-h(s).
\end{equation}
It is the long-run effect on the reward of taking action $a$ once in state $s$ and following $\pi$ afterwards. By \eqref{eq:poisson}, $\inp{\pi(\cdot|s)}{A(s,\cdot)}=0$ for all $s$.

\section{The Gain--Information Inequality}\label{sec:master}

In this section, we bound the \gls{crd} of an arbitrary policy by the information $K_n$ that it reveals to the supervisor. To this end, we write both quantities as sums of per-step terms, and then compare them step by step.

Let $\bar\psi_t(a|s^t):=\Pr\nolimits_\psi(a_t=a\,|\,s^t)$ be the policy averaged over the past actions, which the supervisor does not observe. It may vary with $t$ and with the state history. Since $s_{t+1}$ is drawn from $T(\cdot|s_t,a_t)$ whatever the earlier history, its law given $s^t$ is $T_{s_t}\bar\psi_t(\cdot|s^t)$. The averaged policy induces the same law of the state trajectory as $\psi$, and the same expected reward, so $K_n$ and the \gls{crd} depend on $\psi$ only through $\bar\psi_t$. The initial state has the same law under both $\psi$ and $\pi$, so the chain rule gives
\begin{equation}\label{eq:chain}
K_n(\psi)=\E_\psi\Big[\sum_{t=0}^{n-1}D_t\Big],\;
D_t:=\KL{T_{s_t}\bar\psi_t(\cdot|s^t)}{T^\pi(\cdot|s_t)}.
\end{equation}

The following identity is a form of the performance difference lemma \cite{kakade2002approximately,cao2007stochastic}. We state it for history-dependent policies, and keep the boundary term, which matters at finite $n$. Let $d_n^\psi$ be the law of $s_n$ under $\psi$.

\begin{lemma}[Gain identity]\label{lem:gain}
Under Assumption~\ref{ass:irr}, for all $\psi\in\Pi$ and $n\ge1$,
\begin{equation*}
\Delta J_n(\psi)=\E_\psi\Big[\sum_{t=0}^{n-1}\inp{\bar\psi_t(\cdot|s^t)}{A(s_t,\cdot)}\Big]+\inp{d_n^\pi-d_n^\psi}{h}.
\end{equation*}
\end{lemma}
\begin{proof}
By \eqref{eq:adv}, $\E_\psi[r(s_t,a_t)-\Jbar+h(s_{t+1})-h(s_t)]=\E_\psi[A(s_t,a_t)]$, and conditioning on $s^t$ gives $\E_\psi[A(s_t,a_t)]=\E_\psi[\inp{\bar\psi_t(\cdot|s^t)}{A(s_t,\cdot)}]$. Summing over $t$, the terms in $h$ telescope:
\begin{equation*}
J_n(\psi)-n\Jbar=\E_\psi\Big[\sum_{t=0}^{n-1}\inp{\bar\psi_t(\cdot|s^t)}{A(s_t,\cdot)}\Big]+\inp{d_0-d_n^\psi}{h}.
\end{equation*}
For $\psi=\pi$ the sum vanishes since $\inp{\pi(\cdot|s)}{A(s,\cdot)}=0$. Subtracting the two cases gives the claim.
\end{proof}

Lemma~\ref{lem:gain} removes the temporal coupling from the reward: the effect of a deviation on all future rewards is contained in $A$, up to a bounded term that compares the final state distributions. It is therefore enough to compare the gain and the information of a single step. Let $\spn_s(A)$ be the span of $A(s,\cdot)$ over $\cA(s)$.

\begin{theorem}[Gain--information inequality]\label{thm:master}
Under Assumptions~\ref{ass:irr} and~\ref{ass:id}, for all $n\ge1$ and all $\psi\in\Pi$ with $K_n(\psi)<\infty$,
\begin{equation*}
|\Delta J_n(\psi)|\le\Big(C_\pi\sqrt n+\frac{\spn(h)}{\sqrt2}\Big)\sqrt{K_n(\psi)},
\end{equation*}
where $C_\pi:=\max_{s\in\cS}\spn_s(A)/(\sqrt2\,c_s)$.
\end{theorem}
\begin{proof}
Since $K_n(\psi)<\infty$, \eqref{eq:chain} implies that $\bar\psi_t(\cdot|s^t)$ is supported on $\cA(s_t)$ almost surely for all $t<n$. Let $x_t:=\bar\psi_t(\cdot|s^t)-\pi(\cdot|s_t)$, whose entries sum to zero. Writing $s=s_t$,
\begin{align}
|\inp{\bar\psi_t(\cdot|s^t)}{A(s,\cdot)}|&=|\inp{x_t}{A(s,\cdot)}|\le\tfrac12\spn_s(A)\|x_t\|_1\nonumber\\
&\le\frac{\spn_s(A)}{2c_s}\|T_sx_t\|_1\nonumber\\
&\le\frac{\spn_s(A)}{2c_s}\sqrt{2D_t}\le C_\pi\sqrt{D_t}.\label{eq:step}
\end{align}
The equality uses $\inp{\pi(\cdot|s)}{A(s,\cdot)}=0$, the first inequality holds because the entries of $x_t$ sum to zero, the second follows from \eqref{eq:cs}, and the third from Pinsker's inequality. By the Cauchy-Schwarz and Jensen inequalities and \eqref{eq:chain},
\begin{equation*}
\E_\psi\Big[\sum_{t=0}^{n-1}\sqrt{D_t}\Big]\le\sqrt{n}\,\E_\psi\Big[\Big(\sum_{t=0}^{n-1}D_t\Big)^{1/2}\Big]\le\sqrt{nK_n(\psi)}.
\end{equation*}
For the boundary term in Lemma~\ref{lem:gain}, since $d_n^\psi$ and $d_n^\pi$ are marginals of $P_n^\psi$ and $P_n^\pi$, respectively, and by Pinsker's inequality,
\begin{equation} \label{eq:boundary}
|\inp{d_n^\pi-d_n^\psi}{h}|\le\spn(h)\TV{P_n^\psi}{P_n^\pi}\le\spn(h)\sqrt{K_n(\psi)/2}.
\end{equation}
Adding the two bounds completes the proof.
\end{proof}

The constant $C_\pi$ captures the interplay between the reward advantage of deviating from the default policy and the detectability of such deviations. The bound becomes less restrictive when, in some state, the advantages of the available actions vary substantially, or markedly different action distributions induce similar next-state distributions.

Theorem~\ref{thm:master} also implies that an adversary cannot sustain a strictly positive increase in average reward under a fixed \gls{kl} budget. Indeed, for $C_\pi>0$, if $\Delta J_n(\psi)\ge\rho n$ for some constant $\rho>0$, then $K_n(\psi)\ge(\rho/C_\pi)^2n-o(n)$.

\begin{remark}[Nominal performance]
Theorem~\ref{thm:master} is stated from the viewpoint of the adversary and its private reward $r$. Applied instead to the supervisor's own reward function $r_{\mathrm p}$, with $h$, $A$, and $C_\pi$ computed for $r_{\mathrm p}$, it bounds how much an adversary can degrade the nominal performance.
\end{remark}
\begin{remark}[Observed actions]\label{rem:actions}
If the supervisor also sees the actions, then $D_t$ becomes $\KL{\psi_t}{\pi}$, evaluated at the current history and state. The proof goes through with $\|x_t\|_1\le\sqrt{2D_t}$ in place of the last two steps of \eqref{eq:step}. Thus Theorem~\ref{thm:master} holds with $c_s=1$ and without Assumption~\ref{ass:id}, and $\cA(s)$ is now the support of $\pi(\cdot|s)$. The factor $1/c_s$ is therefore the advantage that the adversary draws from the actions not being observed by the supervisor.
\end{remark}

\section{The Square-Root Law}\label{sec:law}
We now impose the covertness budget \eqref{eq:budget} with fixed $\eps\in(0,1]$, and show that the largest \gls{crd} grows as $\sqrt n$, unless the default policy is already gain optimal for the adversary's reward among admissible policies.

\begin{theorem}[Converse]\label{thm:converse}
Let Assumptions~\ref{ass:irr} and~\ref{ass:id} hold. For every $n\ge1$ and $\eps\in[0,1]$, every policy $\psi\in\Pi$ that meets the budget \eqref{eq:budget} satisfies
\begin{equation*}
|\Delta J_n(\psi)|\le\eps\big(\sqrt2\,C_\pi\sqrt n+\spn(h)\big).
\end{equation*}
\end{theorem}
\begin{proof}
Substitute $K_n(\psi)\le2\eps^2$ in Theorem~\ref{thm:master}.
\end{proof}

This bound allows randomized, history-dependent policies designed for a specific horizon. We next show when a stationary policy attains the same order.

Let $\phi$ be a deterministic policy that is greedy with respect to the advantage function, and let $A^*(s)$ denote the corresponding advantage in state $s$:
\begin{equation*}
\phi(s)\in\argmax_{a\in\cA(s)}A(s,a),\qquad A^*(s):=A(s,\phi(s)).
\end{equation*}
Since $A(s,\cdot)$ averages to zero under $\pi(\cdot|s)$, we have $A^*(s)\ge0$. For $\lambda\in[0,1]$, consider the stationary \emph{mixture policy}
\begin{equation*}
\phi_\lambda(a|s):=(1-\lambda)\pi(a|s)+\lambda\mathbf{1}\{a=\phi(s)\}.
\end{equation*}
At each step, the adversary independently chooses whether to follow $\phi$ or $\pi$ for that step. Let $T^\phi(\cdot|s):=T(\cdot|s,\phi(s))$ and $\Delta T:=T^\phi-T^\pi$. Then $T^{\phi_\lambda}=T^\pi+\lambda\Delta T$.

Define the mean greedy advantage under $d^\pi$ and the maximum chi-square divergence between corresponding rows of $T^\phi$ and $T^\pi$ by
\begin{equation*}
\bar A:=\inp{d^\pi}{A^*}, \qquad \chi:=\max_{s}\sum_{s'}\frac{(\Delta T(s'|s))^2}{T^\pi(s'|s)},
\end{equation*}
where the sum is over the support of $T^\pi(\cdot|s)$ and $\chi<\infty$ since $\phi(s)$ is admissible.

In state $s$, the expected advantage is $\lambda A^*(s)$, while the one-step \gls{kl} divergence is at most $\lambda^2\chi$. This suggests choosing $\lambda$ of order $1/\sqrt n$. To account for the changes in the state visitation frequencies, let $g$ solve \eqref{eq:poisson} for $f=A^*$, so that $g-T^\pi g=A^*-\bar A\mathbf{1}$.

\begin{theorem}[Achievability]\label{thm:achiev}
Let Assumptions~\ref{ass:irr} and~\ref{ass:id} hold and suppose $\bar A>0$. Then $\chi>0$, and for $\eps\in[0,1]$ the stationary policy $\phi_{\lambda_n}$ with
\begin{equation*}
\lambda_n:=\min\left\{1,\,\eps\sqrt{\frac{2}{n\chi}}\right\}
\end{equation*}
meets the budget \eqref{eq:budget} for every $n\ge1$. For $n\ge2\eps^2/\chi$,
\begin{equation}\label{eq:achiev}
\Delta J_n(\phi_{\lambda_n})\ge\eps\sqrt{\frac{2}{\chi}}\,\bar A\sqrt n-\Big(1+\frac{2\eps^2}{\chi}\Big)\spn(g)-\eps\spn(h).
\end{equation}
\end{theorem}
\begin{proof}
Since $\bar A>0$, then $A^*(s)>0$ for some $s$. In that state, $\pi(\phi(s)|s)<1$, since the mean advantage under $\pi$ is zero. By Assumption~\ref{ass:id}, $T^\phi(\cdot|s)\ne T^\pi(\cdot|s)$, hence $\chi>0$.

\textit{\gls{kl} budget.} Since $T^{\phi_\lambda}-T^\pi=\lambda\Delta T$, the chi-square divergence of each row of $T^{\phi_\lambda}$ from the corresponding row of $T^\pi$ is at most $\lambda^2\chi$. The \gls{kl} divergence is bounded by the chi-square divergence. Hence, by \eqref{eq:chain}, $K_n(\phi_\lambda)\le n\lambda^2\chi$, so $K_n(\phi_{\lambda_n})\le2\eps^2$.

\textit{Reward difference.} Since $\inp{\phi_\lambda(\cdot|s)}{A(s,\cdot)}=\lambda A^*(s)$, Lemma~\ref{lem:gain} gives
\begin{equation}\label{eq:gain1}
\Delta J_n(\phi_\lambda)=\lambda\,\E_{\phi_\lambda}\Big[\sum_{t=0}^{n-1}A^*(s_t)\Big]+\inp{d_n^\pi-d_n^{\phi_\lambda}}{h}.
\end{equation}
The states in \eqref{eq:gain1} follow the attacked chain, whereas $\bar A$ is an average under $d^\pi$. To relate the two, we use the Poisson equation for $g$ to write
\begin{align*}
A^*(s)-\bar A&=g(s)-(T^{\phi_\lambda}g)(s)+\lambda(\Delta T\,g)(s)\\
&\ge g(s)-(T^{\phi_\lambda}g)(s)-\lambda\spn(g).
\end{align*}
Indeed, $(\Delta T\,g)(s)$ is the difference of two expectations of $g$. Under $\phi_\lambda$, $(T^{\phi_\lambda}g)(s_t)=\E_{\phi_\lambda}[g(s_{t+1})\,|\,s_t]$. Taking expectations and
summing over $t$, the terms in $g$ telescope to $\E_{\phi_\lambda}[g(s_0)-g(s_n)]$, which is at least $-\spn(g)$. Thus,
\begin{equation*}
\E_{\phi_\lambda}\Big[\sum_{t=0}^{n-1}A^*(s_t)\Big]\ge n\bar A-(1+n\lambda)\spn(g).
\end{equation*}
Substituting into \eqref{eq:gain1} gives, for every $\lambda\in[0,1]$,
\begin{equation}\label{eq:gain2}
\Delta J_n(\phi_\lambda)\ge n\lambda\bar A-(\lambda+n\lambda^2)\spn(g)+\inp{d_n^\pi-d_n^{\phi_\lambda}}{h}.
\end{equation}
Choosing $\lambda$ of order $1/\sqrt n$ makes $n\lambda$ of order $\sqrt n$ while keeping $n\lambda^2$ bounded. Now set $\lambda=\lambda_n$. Since $K_n(\phi_{\lambda_n})\le2\eps^2$, \eqref{eq:boundary} gives $|\inp{d_n^\pi-d_n^{\phi_{\lambda_n}}}{h}|\mathrel{\le}\eps\spn(h)$.
For $n\ge2\eps^2/\chi$, we have $\lambda_n=\eps\sqrt{2/(n\chi)}\le1$ and $n\lambda_n^2=2\eps^2/\chi$. Using $\lambda_n\le1$ in \eqref{eq:gain2} gives \eqref{eq:achiev}.
\end{proof}

The adversary needs neither memory nor time variation to attain the optimal order. It only needs to know the horizon $n$ in order to choose $\lambda_n$.
We now show that $\bar A>0$ precisely when an admissible policy can improve the long-run average reward.

The \emph{gain} of a policy $\psi$ is $\limsup_{n\to\infty}J_n(\psi)/n$. We call $\pi$ \emph{gain optimal} for $r$ if no policy in $\Pi$ using only admissible actions has a larger gain.

\begin{theorem}[Square-root law]\label{cor:law}
Let Assumptions~\ref{ass:irr} and~\ref{ass:id} hold, fix $\eps\in(0,1]$, and let $G_n$ be the supremum of the \gls{crd} over all policies in $\Pi$ that meet the budget \eqref{eq:budget}. The following statements are equivalent:
\begin{enumerate}
\item $\pi$ is not gain optimal for $r$;
\item $A(s,a)>0$ for some $s$ and some $a\in\cA(s)$;
\item $G_n=\Theta(\sqrt n)$.
\end{enumerate}
When these conditions hold, the order $\sqrt n$ is attained by the sequence of stationary policies $(\phi_{\lambda_n})_{n\ge1}$. Otherwise, $0\le G_n\le\eps\spn(h)$ for all $n$.
\end{theorem}
\begin{proof}
By Assumption~\ref{ass:irr}, $d^\pi(s)>0$ for all $s$. Since $A^*(s)\ge0$, condition 2) is equivalent to $\bar A>0$. It remains to treat the cases $\bar A=0$ and $\bar A>0$.

\emph{Case $\bar A=0$:} No admissible action has positive advantage, so only the boundary term in Lemma~\ref{lem:gain} can contribute. By \eqref{eq:boundary}, for any policy $\psi$ using only admissible actions, we have
$\Delta J_n(\psi)\le\inp{d_n^\pi-d_n^\psi}{h}\le\spn(h)\min\big\{1,\sqrt{K_n(\psi)/2}\big\}.$
The bound $\spn(h)$ does not grow with $n$, so $\pi$ is gain optimal. For policies that meet the budget, the right-hand side is at most $\eps\spn(h)$, and $\pi$ itself meets the budget, so $0\le G_n\le\eps\spn(h)$. Hence 1), 2), and 3) all fail.

\emph{Case $\bar A>0$:} We show that $\phi_\lambda$ has a larger gain than $\pi$ for a small fixed $\lambda$. By \eqref{eq:gain2} and the first inequality in \eqref{eq:boundary}, $\Delta J_n(\phi_\lambda)\ge n\lambda\bar A-(\lambda+n\lambda^2)\spn(g)-\spn(h)$ for every $\lambda\in[0,1]$. Dividing by $n$ and letting $n\to\infty$, the gain of $\phi_\lambda$ exceeds that of $\pi$ by at least $\lambda\bar A-\lambda^2\spn(g)$, which is positive for small $\lambda$, so $\pi$ is not gain optimal. Finally, Theorems~\ref{thm:converse} and~\ref{thm:achiev} give $G_n=\Theta(\sqrt n)$, and 1), 2), and 3) all hold.
\end{proof}

Thus, no intermediate growth rate between $\Theta(1)$ and $\Theta(\sqrt n)$ is possible. Condition 2) is easy to check from the bias of $\pi$, and depends on neither $\eps$ nor $n$. Moreover, memory and time variation cannot improve the order of the maximum \gls{crd} under a \gls{kl} budget. Section~\ref{sec:tv} shows that this changes under a total variation constraint.

\section{Covertness in Total Variation}\label{sec:tv}
We now drop the budget and require only $\eps$-covertness:
\begin{equation}\label{eq:tv}
\TV{P_n^\psi}{P_n^\pi}\le\eps .
\end{equation}
Theorem~\ref{thm:achiev} still applies. The next theorem shows that the converse still holds for stationary policies, but fails in general.

\begin{theorem}[Total variation]\label{thm:tv}
Let Assumptions~\ref{ass:irr} and~\ref{ass:id} hold and let $\eps\in(0,1)$.
\begin{enumerate}
\item There is an $n_0$, which depends only on $\eps$, $d_0$, and $T^\pi$, such that for all $n\ge n_0$ every $\eps$-covert stationary policy $\psi$ that uses admissible actions has
\begin{equation*}
|\Delta J_n(\psi)|\le2\sqrt2\,C_\pi\sqrt{\frac{n}{d_{\min}}\log\frac{4}{1-\eps}}+\eps\spn(h),
\end{equation*}
where $d_{\min}:=\min_sd^\pi(s)$.
\item If $\pi$ is not gain optimal, there is a $\rho>0$, which depends only on the \gls{mdp} and $\pi$, and for each $\eps$ an $\eps$-covert policy $\psi\in\Pi$ with $\Delta J_n(\psi)\ge\eps(\rho n-\spn(g)-\spn(h))$ for all $n\ge1$.
\end{enumerate}
\end{theorem}
\begin{proof}
\emph{1)} Fix $s$, and let $\Delta_s:=\|T^\psi(\cdot|s)-T^\pi(\cdot|s)\|_1$ and $m:=\lceil d^\pi(s)n/2\rceil$. Let $B$ be the set of states $s'$ with $T^\psi(s'|s)>T^\pi(s'|s)$, so that $T^\psi(B|s)-T^\pi(B|s)=\Delta_s/2$. Under a stationary policy, the successors of $s$ at its successive visits can be read from an i.i.d.\ sequence with law $T^\psi(\cdot|s)$ or $T^\pi(\cdot|s)$. Let $Z$ be the fraction of the first $m$ transitions from $s$ that end in $B$, and let $N$ be the number of visits to $s$ before time $n$. Consider the detector that raises an alarm if $N<m$ or if $Z\ge T^\pi(B|s)+\Delta_s/4$. It only needs $Z$ when $N\ge m$, in which case $Z$ is a function of $s^n$. With $e:=\exp(-m\Delta_s^2/8)$, Hoeffding's inequality gives
\begin{equation*}
\alpha_n\le\Pr\nolimits_\pi(N<m)+e,\qquad \beta_n\le e.
\end{equation*}
By the ergodic theorem, $N/n\to d^\pi(s)$ in probability under $\pi$, so there exists $n_0$ such that $\Pr_\pi(N<m)\le(1-\eps)/2$ for all $s$ and $n\ge n_0$. Since $\psi$ is $\eps$-covert, $\alpha_n+\beta_n\ge1-\eps$, so $2e\ge(1-\eps)/2$, that is,
\begin{equation*}
\Delta_s\le\sqrt{\frac{8}{m}\log\frac{4}{1-\eps}}\le4\sqrt{\frac{1}{d_{\min}n}\log\frac{4}{1-\eps}}.
\end{equation*}
The first two lines of \eqref{eq:step} bound each term in Lemma~\ref{lem:gain} by $C_\pi\Delta_{s_t}/\sqrt2$, and the first inequality of \eqref{eq:boundary} directly bounds the boundary term by $\eps\spn(h)$. Summing over $t$ proves the claim.

\emph{2)} By Theorem~\ref{cor:law} and its proof, $\bar A>0$, and there are $\lambda\in(0,1]$ and $\rho>0$ with $\Delta J_n(\phi_\lambda)\ge\rho n-\spn(g)-\spn(h)$ for all $n$. Let the adversary flip a coin before time $0$. With probability $\eps$ it follows $\phi_\lambda$ throughout, and otherwise it follows $\pi$ throughout. The conditional law of $a_t$ given the history defines an equivalent policy $\psi\in\Pi$. Then $P_n^\psi=(1-\eps)P_n^\pi+\eps P_n^{\phi_\lambda}$, so $\TV{P_n^\psi}{P_n^\pi}=\eps\TV{P_n^{\phi_\lambda}}{P_n^\pi}\le\eps$, and $\Delta J_n(\psi)=\eps\Delta J_n(\phi_\lambda)$.
\end{proof}

A stationary attack perturbs every trajectory slightly, and the evidence accumulates over time. The attack in part~2 instead changes the trajectory with probability $\eps$ only, so the total variation is at most $\eps$, however large the change is. A \gls{kl} budget rules out such attacks, since the \gls{kl} divergence has no such cap: by Theorem~\ref{thm:master}, this attack has $K_n\ge(\eps\rho/C_\pi)^2n-o(n)$, which exceeds any fixed budget for large $n$.

\section{Example}\label{sec:example}
Consider a machine that is healthy ($s=1$) or degraded ($s=2$). Under careful operation ($a=1$), the probability of being healthy at the next state is $0.9$ from state $s=1$ and $0.5$ from $s=2$. Careless operation ($a=2$) reduces both probabilities by $\theta\in(0,\tfrac12]$. The default policy chooses $a=1$ with probability $0.8$ in both states. The adversary's reward is $r(s,a)=\mathbf{1}\{s=2\}+b\,\mathbf{1}\{a=2\}$ with $b\ge0$.

Solving \eqref{eq:poisson} gives $\spn(h)=5/3$, and hence $A(s,2)-A(s,1)=b+\theta(h(2)-h(1))=b+\tfrac53\theta$ in both states. The greedy action is $\phi(s)=2$, and $A^*(s)=\bar A=0.8(b+\tfrac53\theta)$ for both states, so $\spn(g)=0$. We have $c_s=\theta$ in both states and $\chi=(0.8\theta)^2/(q(1-q))$ with $q:=0.9-0.2\theta$. The coefficients of $\eps\sqrt n$ in Theorems~\ref{thm:converse} and~\ref{thm:achiev} are therefore
\begin{equation*}
\sqrt2\,C_\pi=\frac53+\frac b\theta,\qquad \sqrt{\frac2\chi}\,\bar A=\sqrt{2q(1-q)}\,\Big(\frac53+\frac b\theta\Big),
\end{equation*}
which agree within a factor of $2.4$ for all $b$ and $\theta$. For fixed $b>0$, both scale as $b/\theta$ as $\theta\to0$: the careless action becomes nearly invisible while its direct profit remains.

Table~\ref{tab:example} reports exact \glspl{crd} for $b=0$, where all of the gain comes from the increase in the expected number of steps spent in state $2$. The attack $\phi_{\lambda_n}$ of Theorem~\ref{thm:achiev} uses less than half of the budget. The best stationary attack within the budget, found numerically, comes within a factor of $1.25$ of the upper bound of Theorem~\ref{thm:converse} for $n\ge10^6$. The coin-flip attack of Theorem~\ref{thm:tv} with $\lambda=1$ is also $\eps$-covert, but gains linearly in $n$.

\begin{table}[t]
\centering
\caption{Exact \gls{crd} for $b=0$, $\theta=0.3$, $\eps=0.1$, $s_0=1$}
\label{tab:example}
\begin{tabular}{@{}lcccc@{}}
\toprule
 & \multicolumn{3}{c}{Within the \gls{kl} budget} & $\eps$-covert only\\
\cmidrule(lr){2-4}\cmidrule(l){5-5}
$n$ & $\phi_{\lambda_n}$ & best stationary & upper bound & coin flip\\
\midrule
$10^2$ & $0.85$ & $1.34$ & $1.83$ & $3.9$\\
$10^6$ & $86.41$ & $135.11$ & $166.83$ & $4.0\cdot10^4$\\
$10^{10}$ & $8640.99$ & $13509.95$ & $16666.83$ & $4.0\cdot10^8$\\
\bottomrule
\end{tabular}
\end{table}

\section{Conclusion}
We proved that a \gls{kl} covertness budget limits an adversary that controls the actuator of an \gls{mdp} to a cumulative gain of order $\sqrt n$ over $n$ steps, whatever its memory or randomization are, and that a stationary perturbation of size $1/\sqrt n$ attains this order whenever there is anything to gain in the long run. If the detection error is constrained instead, the law survives for stationary attacks but fails in general. Several extensions could be explored, such as the exact constant in front of $\sqrt n$, supervisors that decide sequentially, and supervisors that do not know the adversary's policy.

\clearpage 
\section*{Acknowledgment}
In accordance with IEEE policy, the authors disclose that an AI system (Claude, Anthropic) was used to edit the text, to develop and verify the proofs, and to write the code that produced Table~\ref{tab:example}. The authors have verified all content and take full responsibility for it.

\bibliographystyle{IEEEtran}
\bibliography{isit_references}

\end{document}